\documentclass[sigconf]{acmart}

\usepackage{xspace}
\usepackage[dvipsnames]{xcolor}
\usepackage{color}
\usepackage{colortbl}
\usepackage{makecell}
\usepackage{multirow}
\usepackage{geometry}
\usepackage{pifont}

\usepackage{listings}
\usepackage{enumitem}

\usepackage[most]{tcolorbox}

\lstdefinelanguage{json}{
  basicstyle=\ttfamily,
  sensitive=true,
  morestring=[b]",
  moredelim=[s][\bfseries\color{black}]{\{}{\}},
  moredelim=[s][\bfseries\color{blue}]{[}{]},
  morekeywords={true,false,null}
}

\usepackage[lined,boxed,vlined,ruled,linesnumbered]{algorithm2e}

\usepackage{framed}
\definecolor{shadecolor}{rgb}{0.92,0.92,0.92}

\newcommand{\baseurl}{https://github.com/TsinghuaDatabaseGroup/SQL2SQLBench}
\newcommand{\pnum}{920 }

\newcommand{\blue}[1]{\textcolor{blue}{#1}}

\definecolor{ReviewPurple}{RGB}{90, 50, 180}

\setcopyright{none}
\renewcommand\footnotetextcopyrightpermission[1]{} 
\newcommand\vldbdoi{XX.XX/XXX.XX}
\newcommand\vldbpages{XXX-XXX}
\newcommand\vldbvolume{14}
\newcommand\vldbissue{1}
\newcommand\vldbyear{2020}
\newcommand\vldbauthors{\authors}
\newcommand\vldbtitle{\shorttitle} 
\newcommand\vldbavailabilityurl{URL_TO_YOUR_ARTIFACTS}
\newcommand\vldbpagestyle{plain} 

\newcommand{\hi}[1]{\vspace{.25em} \noindent {\bf #1} }

\newcommand{\oursys}{\texttt{SQL2SQLBench}\xspace}

\newcommand{\ddl}{\texttt{TPDL}\xspace}

\newcommand{\orapg}{\texttt{Ora2Pg}\xspace}
\newcommand{\sqlglot}{\texttt{SQLGlot}\xspace}

\newcommand{\sqlines}{\texttt{SQLines}\xspace}
\newcommand{\vanilladeepseek}{\texttt{DeepSeek-R1}\xspace}

\newcommand{\deepseekv}{\texttt{DeepSeek-V3}\xspace}

\newcommand{\qwen}{\texttt{Qwen3-30B-A3B}\xspace}
\newcommand{\qwencoder}{\texttt{Qwen3-Coder-30B-A3B-Instruct}\xspace}

\newcommand{\cracksql}{\texttt{CrackSQL}\xspace}
\newcommand{\mallet}{\texttt{Mallet}\xspace}
\newcommand{\gpt}{\texttt{GPT-4o}\xspace}
\newcommand{\claude}{\texttt{Claude Sonnet 4.6}\xspace}

\usepackage{bm}
\usepackage{revision}

\theoremstyle{definition}

\makeatletter
\newcommand{\removelatexerror}{\let\@latex@error\@gobble}
\makeatother

\renewcommand{\thetable}{\Roman{table}}
\renewcommand{\thefigure}{\Roman{figure}}

\begin{document}
\title{\oursys: A Benchmark for Database Dialect Translation}



\setcounter{page}{1}
\setcounter{figure}{0}
\setcounter{table}{0}
\renewcommand{\thetable}{\arabic{table}}
\renewcommand{\thefigure}{\arabic{figure}}

\pagenumbering{arabic}

\acmConference[KDD '27]{KDD 2027}{August 1--5, 2027}{San Jose, CA, USA}

\author{Yuyang Gao}
\affiliation[obeypunctuation=true]{%
  \institution{Tsinghua University}, \country{China}
}
\email{gaoyy25@mails.tsinghua.edu.cn}

\author{Zhaoyan Sun}
\affiliation[obeypunctuation=true]{%
  \institution{Tsinghua University}, \country{China}
}
\email{szy22@mails.tsinghua.edu.cn}

\author{Guoliang Li}
\affiliation[obeypunctuation=true]{%
  \institution{Tsinghua University}, \country{China}
}
\email{liguoliang@tsinghua.edu.cn}

\begin{abstract}
SQL dialect translation refers to converting a SQL query from one dialect to its equivalent in another dialect. Automating this process is crucial for streamlining database migrations and ensuring cross-system compatibility. Although there are many rule-based and LLM-based dialect translators, the field lacks comprehensive benchmarks to evaluate their effectiveness across diverse real-world scenarios. To address this problem, we propose \oursys, a comprehensive benchmark for database dialect translation. First, we generate a comprehensive dataset with broad coverage in schemas, data values, and diverse dialects, grounded in real-world sources. Second, we propose Translation Point Definition Language (\ddl) to break down translation behaviors into a sequence of translation points (i.e., atomic translation of individual SQL syntactic segments across dialects). Using \ddl, we generate a comprehensive set of SQL translation pairs with fine-grained coverage of translation points, mimicking real-world queries. Third, to evaluate whether SQL dialect translators can correctly translate a source query from one dialect to a target query in another dialect, we design a progressive translation equivalence verification pipeline that combines execution-based verification with dialect-adapted formal verification. Finally, we evaluate state-of-the-art dialect translators using our open-sourced testbed and provide detailed insights.
\end{abstract}


\maketitle

\vspace{-1em}

\section{Introduction}\label{sec:preliminaries}

\label{subsec:def}


Although SQL is a standard language for managing and querying databases, different DBMSs may implement their own variations or extensions of SQL by enhancing the standard to accommodate specific features and performance needs. These variations are known as "dialects". Database dialects include unique functions, operators, data types, or procedural extensions that cater to the specific capabilities of the DBMS. For instance, PostgreSQL~\cite{pg}, MySQL~\cite{mysql}, Oracle~\cite{oracle}, and Microsoft SQL Server~\cite{sqlserver} have their own SQL dialects, which can differ in terms of syntax and available features.

\begin{figure}[!t]
  \centering
  \includegraphics[width=\linewidth]{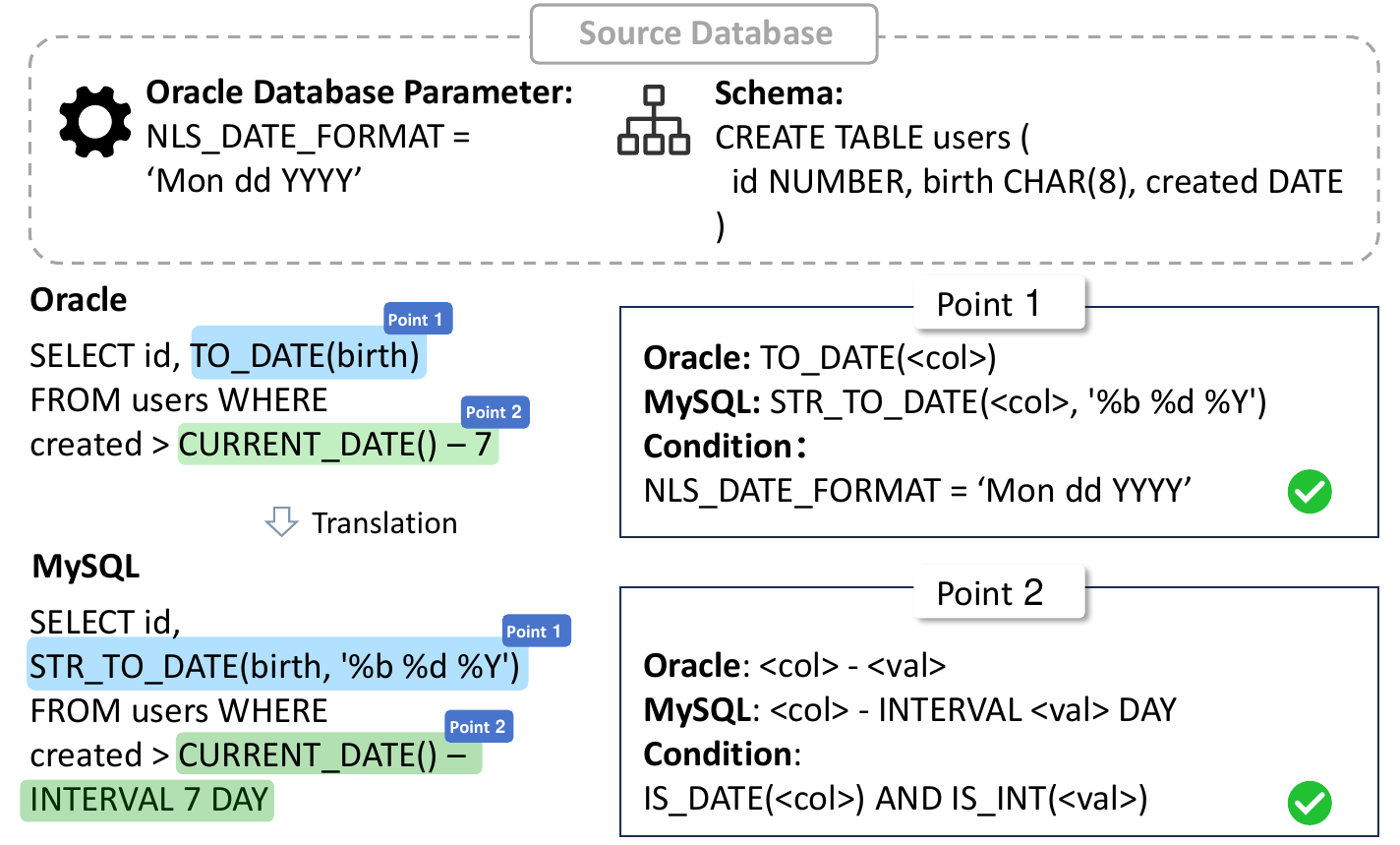}
  \vspace{-2em}
  \caption{Database Dialect Translation Example.}
  \label{fig:intro}
  \vspace{-1.5em}
\end{figure}

SQL dialect translation refers to converting a SQL query from one dialect to its equivalent in another dialect (see \autoref{fig:intro}). Automating this process is crucial for simplifying database migrations and ensuring compatibility across different systems, particularly benefiting applications like NL2SQL~\cite{kim2020natural,li2024dawn}, Object-Relational Mapping (ORM)~\cite{babu2016desh}, and cross-database data analysis~\cite{gavriilidis2023situ}. Existing dialect translators can primarily fall into the following two categories. 


\hi{Rule-based Dialect Translation.} Rule-based translators~\cite{ora2pg,sqlglot,jq,ugo,sqlines} transform SQL queries from one dialect to another by matching predefined dialect translation rules.
However, such translators are often criticized for their \textit{low coverage} of translation cases, since they require tedious efforts from human experts to develop and implement translation rules into the system.


\begin{table}[!t]
\caption{Dialect Translation Coverage of \oursys vs Existing Benchmarks.
}
\vspace{-1.25em}
\label{tab:existing-bench}
\resizebox{\linewidth}{!}{
\begin{tabular}{|c|c|c|c|c|c|c|c|c|c|}
\hline
\textbf{Benchmark} & \textbf{\#Points} & \makecell[c]{\textbf{\#Points/SQL}}
 & \makecell[c]{ \textbf{\#Tables/SQL}} & \textbf{Equivalence Check} & \textbf{Point Label} \\ \hline
BIRD-Dialect~\cite{BIRD} &  72 &  0.67  & 2.0 &  $\times$ & $\times$ \\ \hline
\cracksql~\cite{zhou2025cracksql}   & 135               & 1.5  & 4.5 & $\times$ & $\times$ \\ \hline
PARROT~\cite{zhou2025parrot}  & 854     &  2.6 & 1.6 & $\times$ & $\times$  \\ \hline
\oursys    & \pnum                & 3.6  & 4.7 & \checkmark & \checkmark \\ \hline
\end{tabular}
}
\vspace{-2em}
\end{table}

\hi{LLM-based Dialect Translation.} 
Recent advancements in large language models (LLMs) have demonstrated superior database-domain understanding and generation capabilities~\cite{zhou2024db,sun2025dbot,zhou2024d,sun2025data,sun2024r,li2025data+,li2024dawn,wang2025unify,zhou2025dbaiops,sun2026agenticdatabench,sun2026agentic}, sparking growing interest in the development of LLM-based dialect translators.
For example, \cracksql~\cite{zhou2025cracksql,zhou2025cracking} detects syntax-specific SQL behaviors using failure feedback from the target-dialect database, and leverages retrieved syntax documentation and pre-trained knowledge of LLMs to adapt the SQL query for compatibility with the target dialect.
However, such translators face the critical challenge of \textit{hallucination}~\cite{huang2023survey}, resulting in inconsistent translation accuracy influenced by extraneous factors (e.g., query complexity).

Although SQL dialect translators are available, there is still a lack of benchmarks that comprehensively evaluate their performance across diverse real-world scenarios (see~\autoref{tab:existing-bench}). Existing benchmarks have three significant limitations. First, they cover only a limited range of realistic translation scenarios, focusing on relatively simple queries with few tables, while overlooking practical factors such as the configurations of the source and target databases. Second, they do not provide fine-grained labels for the involved translation patterns, making root-cause analysis of translation errors impossible. Third, they rely on execution results to determine equivalence, which is insufficient for assessing translation accuracy {(e.g., 4 out of 50 query pairs sampled from PARROT~\cite{zhou2025parrot} are found to be inequivalent).} However, developing effective benchmarks for SQL dialect translation has several challenges.

\hi{C1: Comprehensive Dataset.}
Real-world database dialects exhibit diverse characteristics including uncommon data types, reserved keywords, and special data values. However, databases from single source can hardly cover such diverse dialect-specific features, limiting the scope of evaluating translation robustness.

\hi{C2: Diverse SQL Query Pairs.} Although numerous SQL corpora are available from open-source repositories, they lack ground-truth translations across SQL dialects. Furthermore, real-world translation behaviors, such as function replacement and configuration-sensitive transformations, are unevenly distributed across existing resources, and no individual dataset offers comprehensive and fine-grained coverage of these behaviors. There is a critical need to generate translation pairs with controllable coverage while maintaining the characteristics of real-world SQL queries.

\begin{figure*}[!t]\vspace{-1em}
  \centering
\includegraphics[width=.95\linewidth]{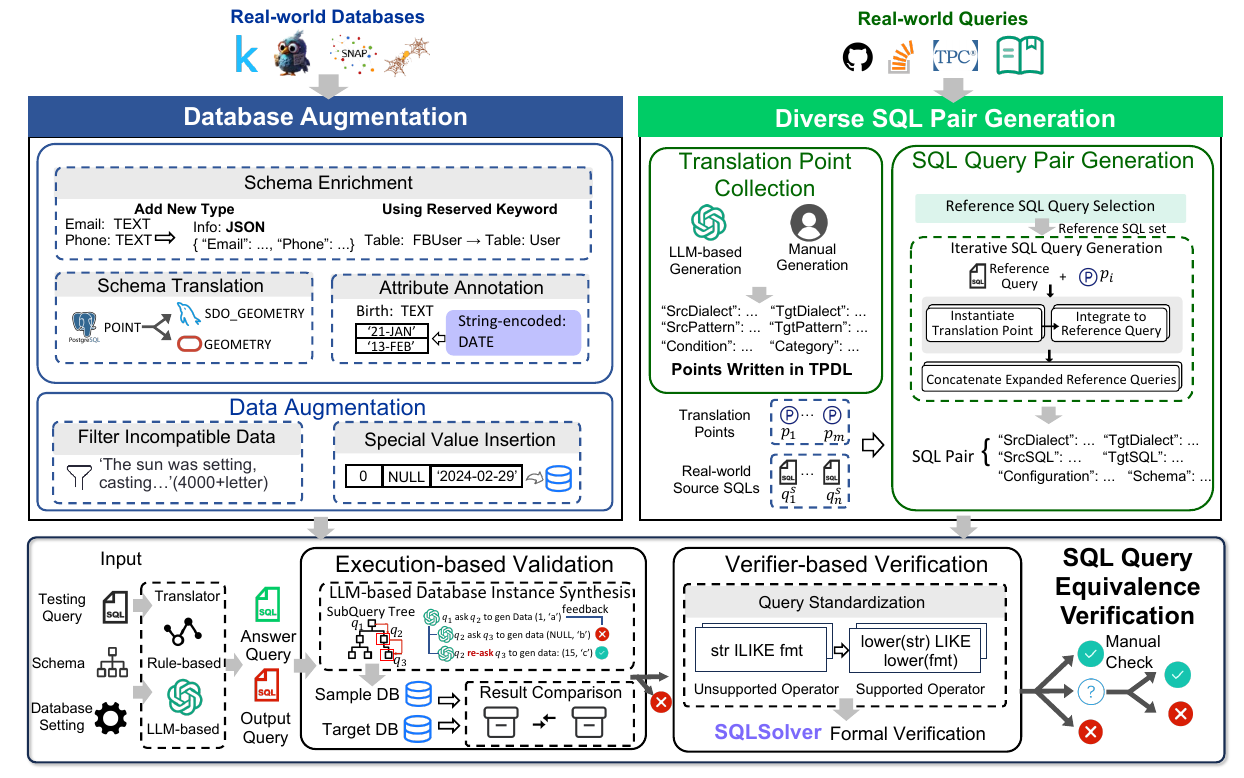}
  \vspace{-1.5em}
  \caption{System Overview of \oursys.}
  \label{fig:overview}
  \vspace{-1.5em}
\end{figure*}

\hi{C3: SQL Query Equivalence Verification.} Evaluating the correctness of SQL dialect translation remains challenging due to the inherent undecidability of determining whether a translated query is semantically equivalent to its source-dialect counterpart~\cite{abiteboul1995foundations}. Existing SQL query equivalence verifiers, including SQLSolver~\cite{sql-solver}, Cosette~\cite{chu2017demonstration, cosette1}, and SPES~\cite{zhou2022spes}, are typically limited by high computational costs, restricted SQL syntax coverage, and insufficient support for dialect-specific behaviors. These limitations motivate the development of a progressive SQL query equivalence verification pipeline that integrates formal verification techniques with lightweight sample execution-based methods to efficiently eliminate obviously incorrect translations. Nevertheless, constructing sample databases that can reliably distinguish erroneous translations from correct ones remains a significant challenge.

To address these challenges, we propose a comprehensive database dialect translation benchmark, called \oursys. First, we collect databases from various real-world sources and enhance them with richer schemas (e.g., multi-dialect translations and additional columns), expanded data (e.g., special values), and a broader set of queries. This improves the coverage of dialect translation scenarios and provides reference data and queries for subsequent SQL pair generation (addressing \textbf{C1}). Next, to systematically enhance the diversity of generated SQL query translation pairs, we propose Translation Point Definition Language (\ddl) to decompose translation behaviors into a sequence of translation points, i.e., translation of a single SQL syntactic fragment across dialects. We collect translation points via LLM-based extraction from documentation and manual inspection. Then, to incorporate various translation points into the query pairs, we instantiate them into SQL fragments based on real-world queries and database schema, assemble them to form the source query, and generate the ground-truth translated query by sequentially applying these points (addressing \textbf{C2}).  Finally, given a dialect translator, we evaluate its effectiveness by verifying the equivalence of the translated query and the source query, through a progressive combination of execution-based and formal verifications.  Specifically, we use LLMs to generate lightweight database instances for execution guided by the hierarchical structure of SQL conditions, and modify formal verifiers by using query rewrite rules to normalize dialect-specific syntax to standard SQL fragments (addressing \textbf{C3}).

\hi{Contributions.} In summary, we make the following contributions:

\noindent (1) We propose \oursys, a comprehensive benchmark for database dialect translation with broad coverage of real-world databases and scenarios, and open-source a testbed for evaluation at \blue{\baseurl}.


\noindent (2) We formalize dialect translation behaviors as translation points, and introduce Translation Point Definition Language (\ddl) to quantify SQL query complexity and diversity.
Using \ddl, we propose to generate a diverse set of query translation pairs with fine-grained coverage of translation points, emulating real-world SQL queries, schemas, and data values (see Section \ref{sec:sqlgen}).

\noindent (3) We propose a progressive SQL query translation equivalence verification pipeline, combining execution-based verification on LLM-generated lightweight database instances with dialect-adapted formal verification (see Section \ref{sec:validation}).






\noindent (4) We have conducted an in-depth empirical study of state-of-the-art dialect translators, offering several insights and highlighting open problems in dialect translation (see Section \ref{sec:experiment}).



\vspace{-.1em}
\section{Overview}\label{sec:framework}
\hi{Database Collection.}
To generate databases covering diverse real-world dialect translation scenarios, we first collect real-world databases from three sources to capture diverse applications and inherent complexity. $(i)$ \emph{Database Documentation.} We collect 1 database from Oracle documentation~\cite{oradb}, covering a wide range of data types and inter-column relationships. $(ii)$ \emph{Open-Source Benchmarks.} We collect 14 databases from widely-used benchmarks (e.g., TPC-H~\cite{TPCH}, TPC-DS~\cite{TPCDS}, BIRD~\cite{BIRD}), which are carefully designed to capture the complexity of real-world database schemas. $(iii)$ \emph{Public Data Platform.} We collect 3 domain-specific databases from popular data platforms like Kaggle~\cite{kaggle} and SNAP~\cite{snap}.


\hi{SQL Query Collection.}
We collect 741 intrinsic SQL queries from these databases.
Despite these queries, we found: $(i)$ some databases lack sufficient query coverage, and $(ii)$ certain dialect-specific features (e.g., rare data types) are not adequately represented. To address this, we collect queries from public code repositories and forums to provide a richer collection of reference queries for benchmark SQL pair generation. Specifically, for databases without associated SQL queries, we collect publicly available queries and adapt them to the corresponding schema. First, we augment queries by searching GitHub repositories using database-specific keywords (e.g., ``TPC-H query'') and retain queries from the top 20 repositories for each database. Second, to capture diverse SQL syntax and features, for each dialect we collect dialect-specific queries using dialect keywords (e.g., ``MySQL query'') and retain queries from the top 20 repositories for each dialect. We also search StackExchange posts tagged with each dialect and exclude simple queries shorter than a predefined threshold. Then, we use an LLM to adapt the collected queries to our database schemas by replacing their table and column identifiers. We retain only queries that execute successfully on the corresponding database, yielding 327 valid queries. For databases with rare data types and limited query coverage, we manually craft 46 queries. 
However, existing queries lack ground-truth translations across dialects, while dialect-specific translation behaviors are scattered across resources. Therefore, we model diverse translation behaviors and compose query pairs to construct a dialect translation dataset with controllable coverage while preserving the characteristics of real-world queries (see Section~\ref{sec:sqlgen}).

\hi{Database Augmentation.} 
Many translation behaviors depend on database-specific schema information, such as data types, column semantics, cross-dialect type mappings, and special values. However, collected real-world database may lack sufficient coverage of such features. Therefore, we augment the collected database to provide comprehensive schema and data value while preserving real-world characteristics. 
\emph{\textbf{(1) Schema Translation.}} We translate each schema across dialects through an Intermediate Representation (IR): given a DDL query, we extract its column definitions and constraints into the IR, and then generate target-dialect DDL using predefined mappings. For example, Oracle \texttt{BINARY\_DOUBLE} is mapped to IR \texttt{DOUBLE} and then to PostgreSQL \texttt{DOUBLE PRECISION}. \emph{\textbf{(2) Schema Enrichment.}} Since collected schemas may miss challenging features, we augment them in three aspects: $(i)$ for uncovered data types such as \texttt{JSON} and \texttt{POINT}, we synthesize them from existing columns, e.g., by forming key-value objects for \texttt{JSON};
$(ii)$ we rename semantically suitable tables and columns using reserved keywords from other dialects; and $(iii)$ we add representative inter-column constraints, such as foreign and self-referencing keys, to model realistic relationships. \emph{\textbf{(3) Column Attribute Annotation.}} To guide realistic query generation (see Section~\ref{sec:sqlgen}), we annotate columns with three attributes: \emph{string-encoded}, when all non-\texttt{NULL} values can be parsed as structured types (e.g., \texttt{DATE}); \emph{categorical}, when the distinct-value ratio is low or the column appears in existing \texttt{GROUP BY} clauses; and \emph{arithmetic}, indicating that the column is suitable for arithmetic operations, as inferred by LLMs from its metadata or query usage. These annotations guide the selection of compatible SQL operations. For example, a string-encoded column storing values such as ``2025-01-01'' can be used in type-conversion functions (e.g., TO\_DATE or STR\_TO\_DATE), while categorical and arithmetic columns guide the selection of GROUP BY and arithmetic operations, respectively. \emph{\textbf{(4) Data Augmentation.}} Data from collected real-world databases require post-processing for two reasons.
First, certain data rows may violate constraints in other dialects.
For example, Oracle does not support some operations for strings exceeding 4000 characters under standard mode. To ensure benchmark consistency across dialects, we filter out such rows.
Second, some columns lack sufficient value diversity for edge-case evaluation. We inject crafted rows with special values when allowed by column constraints (e.g., 0, $\pm$INT\_MAX for integer columns), and explicitly include \texttt{NULL} for nullable columns. Each designated column receives a randomly selected special value, while remaining columns are filled using sequential IDs, incremental random values for uniqueness constraints, or sampling from existing values.

\hi{Unified Testbed.}
Figure~\ref{fig:overview} provides an overview of \oursys. To enable realistic and comprehensive evaluation of SQL dialect translation, \oursys builds a unified testbed that covers diverse real-world scenarios and provides reliable equivalence labels through three key components: database augmentation (see Section~\ref{sec:framework}), diverse SQL pair generation (see Section~\ref{sec:sqlgen}), and SQL query equivalence verification (see Section~\ref{sec:validation}).

\vspace{-.5em}
\section{Diverse SQL Pair Generation}
\label{sec:sqlgen}

Building upon the generated databases, this section presents how to generate a diverse set of SQL translation pairs with extensive coverage. Each pair includes a source SQL for one database and an equivalent target SQL for another database. Since it is challenging to find a large collection of equivalent SQL translation pairs on the Web, we start by obtaining a collection of source SQLs and then translate them into equivalent target SQLs. Each translation involves translation points, which convert parts of an SQL fragment (such as clauses and functions) into their equivalent components in the target dialect. By utilizing these translation points, we not only improve translation accuracy but also increase the diversity and complexity of SQL pairs with different translation points. To achieve this, we first provide a formal definition of translation points, which serve as atomic units of query translation and act as seeds for generating the SQL query pairs and collect a diverse set of translation points (see Section~\ref{subsec:pointdefine}). Finally, we propose a systematic algorithm to generate SQL pairs resembling real-world SQLs, while controlling their translation points to ensure coverage (see Section~\ref{subsec:SQLgen}).

\subsection{Translation Point} \label{subsec:pointdefine}

We introduce a formal Translation Point Definition Language (\ddl), where each translation point specifies an atomic mapping from an SQL fragment in one dialect to its equivalent fragment in another. Based on these translation points, we generate diverse SQL translation pairs by fine-grained composition. Formally,

[\textbf{Point}] ::= 
 [\textbf{SrcDialect}], [\textbf{TgtDialect}], [\textbf{Category}],
 
 ~~~~~~~~~[\textbf{SrcPattern}], [\textbf{Condition}], [\textbf{TgtPattern}]

\ddl uses a six-component structure. $(i)$ ``SrcDialect'' represents the source dialect, e.g., MySQL. $(ii)$ ``TgtDialect'' represents the target dialect, e.g., Oracle. 
$(iii)$ ``Category'' represents the classification of the translation point based on the syntactic role of the transformed SQL fragment. This provides a holistic view of diverse translation points and supports translation point-controlled SQL pair generation, as each translation point must be integrated as a syntactic SQL element corresponding to its Category (see Section \ref{sec:sqlgen}).  $(iv)$ ``SrcPattern'' represents a SQL template in the source dialect that captures dialect-specific syntax, using variables to parameterize SQL elements (e.g., column names) for matching a wide range of concrete SQL fragments~\cite{wang2022wetune,bai2023querybooster}. 
$(v)$ ``Condition'' represents a predicate that constrains the semantic context and database configuration of of the source SQL, the target SQL, or both, ensuring the dialect translation is semantically valid. $(vi)$ ``TgtPattern'' represents the corresponding SQL fragment in the target dialect, which is semantically equivalent to the ``SrcPattern'' but conforms to target dialect syntax. \ddl is dialect-agnostic and supports a wider range of dialect behaviors than existing rule-based translators (see~\autoref{tab:hierarchy}). Next, we elaborate on the components, detailing the definitions and roles of Category, SrcPattern, Condition, and TgtPattern.

\begin{table*}[!t]\vspace{-1em}
\caption{Example Translation Points in \ddl (Keywords in Bold, Variables in \texttt{< >}, User-Defined Functions Prefixed with \texttt{@}).}
\label{tab:hierarchy}
\vspace{-.35cm}
\resizebox{\linewidth}{!}{
\begin{tabular}{|c|c|l|l|l|l|}
\hline
\textbf{Category} & \textbf{Characteristics} & \textbf{SrcPattern} & \textbf{TgtPattern} & \textbf{Condition (Semantic/Configuration)} & \textbf{SrcDialect $\rightarrow$ TgtDialect} \\ \hline
 \multirow{6}{*}{Clause} & \multirow{1}{*}{\begin{tabular}[c]{@{}l@{}}Unsupported Keyword \end{tabular}} & \begin{tabular}[c]{@{}c@{}} \textbf{WHERE} \textbf{ROWNUM} \textbf{<=} <val: @IsInt> \end{tabular} & \begin{tabular}[c]{@{}c@{}} \textbf{LIMIT} <val> \end{tabular} & / & Oracle $\rightarrow$ MySQL \\ \cline{2-6}
  & \multirow{4}{*}{\begin{tabular}[c]{@{}l@{}}Advanced Syntax \end{tabular}} & \begin{tabular}[c]{@{}c@{}} \textbf{/*+ LEADING(}<tbl\_list: @IsTableArray>\textbf{) */} \end{tabular} & \begin{tabular}[c]{@{}c@{}} \textbf{/*+ JOIN\_ORDER(}<tbl\_list>\textbf{) */} \end{tabular} & / & Oracle $\rightarrow$ MySQL \\ \cline{3-6} 
  & & \begin{tabular}[c]{@{}c@{}} \textbf{WITH RECURSIVE} <tbl> \textbf{AS} (<query>) \end{tabular} & \begin{tabular}[c]{@{}c@{}} \textbf{WITH} <tbl> \textbf{AS} (<query>) \end{tabular} & IS\_QUERY(<query>) & PostgreSQL $\rightarrow$ Oracle \\ \cline{3-6} 
  & & \begin{tabular}[c]{@{}c@{}} \textbf{SET} <col> \textbf{=} <val> \end{tabular} & \begin{tabular}[c]{@{}c@{}} <col> \textbf{:=} <val> \end{tabular} & / & MySQL $\rightarrow$ PostgreSQL \\ \cline{3-6} 
  & & \begin{tabular}[c]{@{}c@{}} <col>\textbf{ IN OUT }<val: @IsTypeStr> \end{tabular} & \begin{tabular}[c]{@{}c@{}} <col> \textbf{ INOUT }<val> \end{tabular} & / & Oracle $\rightarrow$ MySQL \\ \cline{2-6} 
  & Syntactic Hallucination & \textbf{ORDER BY} <col> \textbf{ASC} & \textbf{ORDER BY} <col> \textbf{ASC NULLS FIRST} & IS\_NULLABLE(<col>) & MySQL $\rightarrow$ PostgreSQL  \\ \cline{2-6}
  \hline

\multirow{2}{*}{\begin{tabular}[c]{@{}c@{}}Table\end{tabular}} & Unsupported Quoting & <tbl: @WrapInBacktick> (e.g., \textasciigrave t1\textasciigrave) & @RepQuote(<tbl>) (e.g., ``t1'') & / & MySQL $\rightarrow$ PostgreSQL \\ \cline{2-6}
 & Reserved Keyword  & match & \textasciigrave match \textasciigrave & / & PostgreSQL $\rightarrow$ MySQL \\
  \hline
  
\multirow{6}{*}{\begin{tabular}[c]{@{}c@{}}Column\end{tabular}} & \multirow{2}{*}{\begin{tabular}[c]{@{}c@{}}Unsupported \\ Function/Operator \end{tabular}} & <col> \textbf{ILIKE} <val: @IsStr> & \textbf{LOWER(}<col>\textbf{) LIKE LOWER(}<val>\textbf{)} & IS\_STR(<col>) & PostgreSQL $\rightarrow$ Oracle \\ \cline{3-6}
&  & \textbf{CEILING(}<col>\textbf{)}  & \textbf{CEIL(}<col>\textbf{)} & IS\_FLOAT(<col>) & MySQL $\rightarrow$ Oracle \\ \cline{2-6}
 & \multirow{1}{*}{Signature Mismatch} & \textbf{LPAD(}<col>\textbf{,} <val: @IsInt>\textbf{)}&\textbf{LPAD(}<col>\textbf{, }<val>\textbf{, ` ')} & IS\_STR(<col>)  & PostgreSQL $\rightarrow$ MySQL \\ \cline{2-6}
  & \multirow{1}{*}{Syntactic Hallucination} & <col1> \textbf{||} <col2> & \textbf{CONCAT(NULLIF(}<col1>\textbf{, `')\textbf{,} NULLIF(}<col2>\textbf{, `'))} & IS\_STR(<col1>) \&\& IS\_STR(<col2>) & PostgreSQL $\rightarrow$ MySQL \\ \cline{2-6}
    & \multirow{1}{*}{Configuration Sensitivity} & \textbf{TO\_CHAR(}<col>\textbf{)} & \textbf{TO\_CHAR(}<col>\textbf{, 'DD-MON-YY')} & \begin{tabular}[l]{@{}l@{}}IS\_DATE(<col>) \&\& \\ PARA[`DATE\_FORMAT']=`DD-MON-RR' \end{tabular} & Oracle $\rightarrow$ PostgreSQL \\ \hline

 \multirow{4}{*}{\begin{tabular}[c]{@{}c@{}}Value\end{tabular}} & \multirow{1}{*}{Unsupported Format} & <val: @IsQStr> (e.g., Q`\#It's true.\#') & @Escape(<val>) (e.g., `It\textbackslash's true.') & / & Oracle $\rightarrow$ MySQL \\ \cline{2-6}
 & Syntactic Hallucination & \textbf{`'} & \textbf{NULL} & / & Oracle $\rightarrow$ MySQL \\ \cline{2-6}
 & \multirow{2}{*}{Configuration Sensitivity} & \textbf{ARRAY[}<val\_list: @IsIntArray>\textbf{]} & \textbf{CAST(`[}<val\_list>\textbf{]' AS JSON)} & TYPE\_MAP[`ARRAY']=`JSON' & PostgreSQL $\rightarrow$ MySQL \\ \cline{3-6}
 &  & \textbf{CAST(}<val: @IsStr> \textbf{AS DATE)} & \textbf{TO\_DATE(}<val>\textbf{, `YYYY-MM-DD')} &  PARA[`DATE\_FORMAT']=`DD-MON-RR' & MySQL $\rightarrow$ Oracle \\ \hline
\end{tabular}
}
\vspace{-.45cm}
\end{table*}

\hi{Category.}
As shown in~\autoref{tab:hierarchy}, translation points are classified into four categories according to the syntactic role of the transformed SQL fragment: $(i)$ Clause, $(ii)$ Table, $(iii)$ Column, and $(iv)$ Value.
We summarize the characteristics of each category in~\autoref{tab:hierarchy}. Moreover, the category guides SQL pair generation by ensuring that each translation point corresponds to an appropriate SQL syntactic element (see Section~\ref{subsec:SQLgen}).




\hi{SrcPattern and TgtPattern.} Source and target patterns comprise three kinds of symbols, Keyword, Variable, and User-Defined Function, which enable them to match a broad range of SQL statements.

\emph{\textbf{(1) Keyword.}} It refers to the fixed part of SQL patterns, like reserved keywords and operators (see bold elements in \autoref{tab:hierarchy}).

\emph{\textbf{(2) Variable.}} It refers to the variable part of SQL patterns (see elements enclosed by angle brackets in \autoref{tab:hierarchy}).
We categorize variable types based on the syntactic role of the SQL fragment they match: $(i)$ Sub-query, $(ii)$ Clause, $(iii)$ Table, $(iv)$ Column, and $(v)$ Value.
Each type can be further characterized by specific syntactic features (e.g., leading reserved keyword of clause, format of table name), which serve as part of the pattern-matching condition.
During SQL query pair generation, variables are instantiated into SQL fragments using a hybrid method tailored to the variable type (see Section \ref{subsec:SQLgen}).
Besides, we support the data structure of variable-length list of homogeneous variables (e.g., \texttt{<val\_list>} representing a list of the ``Value'' type variables).

\emph{\textbf{(3) User-Defined Function.}}
To capture complex constraints and transformations in the source and target SQL patterns, we further introduce UDFs (see elements prefixed with \texttt{@} in \autoref{tab:hierarchy}).

\hi{Condition.} 
As illustrated in \autoref{tab:hierarchy}, there are two kinds of translation conditions. $(i)$ \emph{Semantic Condition.}
It constrains the semantics of symbols within SQL patterns with respect to schema information.
For example, the condition \texttt{IS\_DATE(<col>)} requires that the expression matched by the ``Column'' type variable \texttt{<col>} yields a result of type \texttt{DATE}, or a type implicitly convertible to \texttt{DATE}.
$(ii)$ \emph{Configuration Condition.}
It defines the database settings required by the translation point, like specific database parameters (e.g., \texttt{PARA[`DATE\_FORMAT']=`DD-MON-RR'}) and cross-dialect data type mapping policy (e.g., \texttt{TYPE\_MAP[`ARRAY']=`JSON'}).



\hi{Translation Point Collection.}
We construct our translation point repository through automatic generation and manual curation. Specifically, we enumerate built-in functions from dialect documentation and identify source-dialect functions without compatible target-dialect counterparts as candidates. For each candidate, we retrieve semantically similar target-dialect elements using documentation embeddings and prompt LLM to synthesize the corresponding translation point, retaining only those that pass equivalence verification (see Section~\ref{sec:validation}). We further augment the repository with manually curated points collected from rule-based translators, documentation, and real-world inequivalent query pairs. The complete collection pipeline is presented in Appendix~\ref{subsec:pointcollect}.

\subsection{SQL Query Pair Generation} \label{subsec:SQLgen} 

\begin{figure}[!t]
  \centering
\hspace*{-1em}\includegraphics[width=0.92\linewidth]{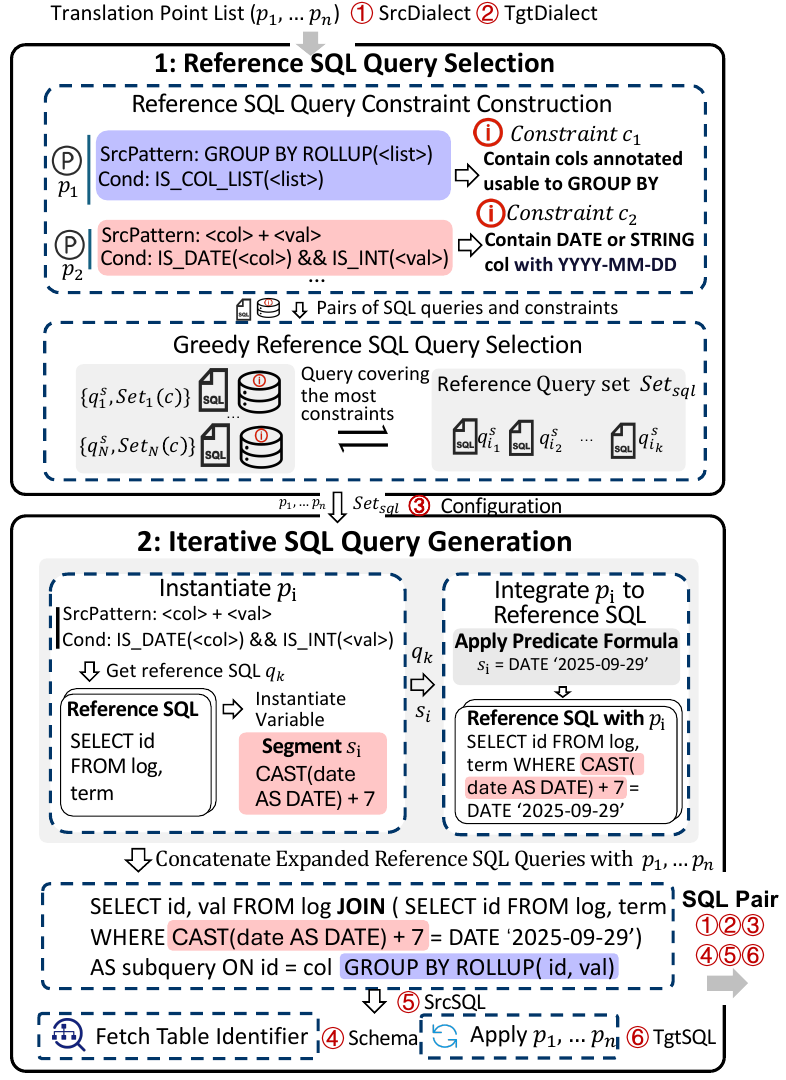}
  \vspace{-1.3em}
  \caption{SQL Query Pair Generation of \oursys.}
  \label{fig:alg-overview}
  \vspace{-1.75em}
\end{figure}

Collected SQL queries provide realistic workloads but are insufficient for comprehensive dialect translation evaluation, as they often lack cross-dialect ground truth and fail to cover diverse translation behaviors within a single query or database. Therefore, we generate SQL translation pairs by systematically composing translation points while preserving real-world SQL characteristics.

The SQL query translation pair demonstrates how to convert a query in the source dialect into its target‑dialect equivalent for various source and target databases. 
Each pair contains six fields:  
$(i)$ ``SrcDialect'' specifies the source dialect of the translation;
$(ii)$ ``TgtDialect'' specifies the target translation dialect;
$(iii)$ ``Configuration'' specifies the required configurations of source and target databases, including database parameters, and cross-dialect data type mapping policy;
$(iv)$ ``Schema'' specifies the schema information of the source database required to parse the source SQL;
$(v)$ ``SrcSQL'' specifies the query to be translated; 
$(vi)$ ``TgtSQL'' specifies the translated equivalent query, adapted for execution in the target database. 
Next, we provide the details of SQL pair generation.

\hi{Step 1: Reference SQL Query Selection.}
Instantiating each translation point as a SQL fragment requires a real-world query to provide elements for variable assignment.
To enhance coherence across fragments instantiated from different points, we propose a greedy reference query selection method that maximizes the sharing of reference queries among the specified points.

\emph{\textbf{(1) Reference SQL Query Constraint Construction.}}
To instantiate a translation point, each variable imposes distinct constraints on the reference query, based on the ``Variable'' type.
$(i)$ Clause/Table/Column-Type. Instantiating such a variable requires the reference query to include a fragment that satisfies the syntactic/semantic/configuration conditions of the variable.
For example, the presence of a \texttt{WINDOW} Clause-Type variable necessitates that the reference query include a \texttt{WINDOW} clause.
Besides, a Column-Type variable constrained by \texttt{IS\_INT(<col>)} requires the presence of a column of \texttt{INT} type or compatible with a built-in formula (e.g., \texttt{EXTRACT(YEAR FROM <col>)}).
$(ii)$ Sub-query/Value-Type. No constraints are imposed, since we readily construct coherent SQL fragments  without extraction from reference queries (see Step 2). 
Accordingly, each point imposes its reference query constraint as the intersection of variable-level constraints. Traversing all specified points produces the overall set of point-level constraints.

\emph{\textbf{(2) Greedy Reference SQL Query Selection.}}
Given the constraints of each point, to maximize reference query sharing, we aim to select a minimal set of reference queries, such that each constraint can be satisfied by at least one of the queries.
This problem is NP-hard~\cite{GROSSMAN199781,chvatal1979greedy}, and we propose a greedy algorithm to get an approximate solution.  
Specifically, we first annotate each reference query with the constraints it satisfies. Then, we greedily select the query covering the largest number of constraints not yet satisfied by previously selected queries.
 We repeat the process until all specified translation points are covered.

\hi{Step 2: Iterative SQL Query Generation.}
Given the selected reference queries, we instantiate each translation point into an SQL fragment, iteratively integrate fragments into shared reference queries, and compose these expanded queries as sub-queries into a complete source query. Meanwhile, we construct the target query by replacing each integrated source-dialect fragment with its target-dialect counterpart.

\emph{\textbf{(1) Instantiating Translation Points.}}
For each translation point, we construct an SQL fragment from its pattern by instantiating variables according to their types.
$(i)$ \textit{Sub-Query-Type Variable.}
We select a collected query involving tables from the reference query or their foreign-key-related tables, and retain those satisfying the variable conditions without introducing additional translation points.
$(ii)$ \textit{Clause-Type Variable.}
We extract a satisfying clause from the reference query.
$(iii)$ \textit{Table/Column-Type Variable.}
We derive expressions from tables and columns in the reference query that satisfy the variable conditions. To improve experssion diversity, we integrate formulas that contain no translation points (e.g., \texttt{EXTRACT(YEAR FROM <col>)}). To generate more realistic SQL queries, for certain translation points, we impose additional constraints on column attributes and inter-table/column relationships, capturing common syntactic and semantic patterns beyond basic validity requirements.
$(iv)$ \textit{Value-Type Variable.}
We sample random values of valid types, except when \texttt{<val>} co-occurs with a Column-Type variable \texttt{<col>} in comparison or pattern-matching operators, where it is sampled from the expression assigned to \texttt{<col>}.
For variable lists, we randomly determine the length and instantiate variables as above while avoiding repetitions.

\emph{\textbf{(2) Integrating Translation Points.}}
To ensure cohesive integration of translation points sharing the same reference query, we incorporate their instantiated SQL fragments into the reference query according to their categories.
Table-, Column-, and Value-category points are inserted into the corresponding clauses (e.g., \texttt{FROM}, \texttt{SELECT}, and \texttt{WHERE}), whereas Clause-category points are expanded into sub-queries to preserve clause dependencies, following the method described later (see Step 2 (3)).
If inserting a point invalidates previously integrated points, we rewrite the fragment or expand it into a \texttt{JOIN} sub-query.

\emph{\textbf{(3) Concatenating Expanded Reference SQL Queries.}} Given the individually expanded reference SQL queries, we iteratively concatenate them to form a complete query by nesting them as subqueries.
Specifically, if two queries share joinable tables in their \texttt{FROM} clauses, including the same table with a primary key or tables with a foreign key relationship, we concatenate these SQL queries coherently using a \texttt{JOIN} sub-query. For one of them, we project its relevant key column into its \texttt{SELECT} list.  Then, we insert this query into the other query as a sub-query in the \texttt{FROM} clause, and establish a join using an equality condition on the corresponding key columns. For example, given the queries \texttt{SELECT STD(value) FROM tbl} and \texttt{SELECT id FROM tbl}, we join the former to the latter to form \texttt{SELECT id FROM tbl JOIN (SELECT id, STD(value) FROM tbl) subquery ON tbl.id = subquery.id}, which projects the key column \texttt{tbl.id} and joins on it.

\vspace{-.5em}

\section{SQL Query Equivalence Verification}
\label{sec:validation}
\vspace{-.25em}

To evaluate a dialect translation method, we apply the method to translate the source queries in the \oursys query pairs and check if the translated queries match the ground-truth target queries. However, existing query equivalence verifier like SQLSolver~\cite{sql-solver}, are time-consuming and cannot support many SQL queries, especially across different dialects. To address this, we propose a progressive verification pipeline that balances accuracy and performance. Our approach leverages LLM-generated sample database instances to enable rapid approximate validation while maintaining rigorous quality standards. We first execute the translated and target queries on the synthesized and real database; any mismatch immediately indicates translation failure (see Section \ref{subsec: execution-equiv}). If the results differ, non-equivalence is concluded; otherwise, we employ semantic equivalence verification using a formal verifier. For cases where verification remains uncertain, we perform manual inspection (see Section \ref{subsec: formal-equiv}). Only 16\% of translated queries need to be manually reviewed in our experiments (see Appendix~\ref{app:verify}).

\vspace{-.25em}
\subsection{Execution-based Equivalence Validation}
\label{subsec: execution-equiv}
\vspace{-.25em}
To ensure consistent execution across real and synthesized databases, we apply two normalization strategies. We replace non-deterministic functions with aligned fixed values and ignore result ordering unless explicitly enforced by a top-level \texttt{ORDER BY} clause.
Next, we detail the LLM-based database instance synthesis.

\hi{LLM-based Database Instance Synthesis.}
Directly using LLMs to synthesize a database instance for a query pair often leads to consistently empty execution results, making it difficult to distinguish incorrect translations with execution results. Therefore, we propose an LLM-based algorithm to synthesize a database instance that includes all rows satisfying the filter conditions of query.
\textit{(1) Sub-Query/CTE Structure Analysis.}
We organize the query into a tree by extracting sub-queries and CTEs, where the root represents the main query and child nodes represent referenced sub-queries/CTEs. To simplify synthesis, each sub-query/CTE is replaced with its alias and treated as a materialized sub-query.
\textit{(2) Hierarchical Database Instance Synthesis.}
Starting from the root, we recursively prompt LLM to synthesize discriminative database instances that execute with non-empty results. The execution result of each materialized sub-query is propagated as an output constraint to its children, whose synthesized instances are verified against the inherited constraints.
\textit{(3) Synthesis Failure Correction.}
If verification fails, we regenerate the corresponding instance using the failure context. After a predefined number of failed attempts, we backtrack to regenerate the parent node with adjusted propagated constraints.

\begin{table}[!t]
\caption{Coverage of \oursys (\ding{182}: MySQL, \ding{183}: PostgreSQL, \ding{184}: Oracle, \ding{185}: SQL Server, \ding{186}: Snowflake, \ding{187}: SQLite, \ding{182} $\rightarrow$ $*$ denotes \ding{182} as the source dialect for translation).}
\vspace{-1em}
\label{tab:point-stat}
\resizebox{.95\linewidth}{!}{
{\footnotesize\begin{tabular}{
|c|c|c|c|c|c|c|c|c|}
\hline
 Category & \ding{182} $\rightarrow *$ &  \ding{183} $\rightarrow *$ & \ding{184} $\rightarrow *$ & \ding{185} $\rightarrow *$ & \ding{186} $\rightarrow *$ & \ding{187} $\rightarrow *$ \\ \hline
 Clause  & 9 & 10 & 25 & 3 & 4 & 3  \\ \hline
 Table  & 13 & 7 & 8 & 13 & 8 & 11 \\ \hline
 Column  & 133 & 142 & 173 & 115 & 106 & 111 \\ \hline
 Value  & 8 & 2 & 12 & 1 & 2 & 1 \\ \hline
 Total  & 163 & 161 & 218 & 132 & 120 & 126 \\ \hline
\end{tabular}}
}
\vspace{-2em}
\end{table}

\vspace{-.75em}
\subsection{Verifier-based Equivalence Verification}
\label{subsec: formal-equiv}

Since existing query equivalence verifiers cannot fully support dialect-specific queries, we integrate query rewrite rules for each dialect to convert dialect-specific syntax into their standard SQL equivalents.
For example, we rewrite \texttt{-1D} in Oracle as \texttt{-1.0} in standard SQL. We use the formal verifier to evaluate the standardized SQL queries. If the verifier returns a definitive result (i.e., true or false), we adopt it as the final decision. If the output is inconclusive (e.g., due to a timeout), we use manual examination for the final equivalence judgment.

\vspace{-.6em}
\section{Experiment}\label{sec:experiment}
\vspace{-.25em}

\subsection{Experimental Setup}
\vspace{-.25em}

We conduct all of the experiments on a Linux server with 250 GB RAM, two Intel(R) Xeon(R)  6242R CPUs @ 3.10GHz, and four NVIDIA 3090 GPUs. We test six widely used database dialects: MySQL v8.0, PostgreSQL v14 (with PostGIS v3.5.0 extension for spatial types), Oracle 19c, SQL Server 2022, SQLite 3.45.1 (with SpatiaLite 5.1.0 extension for spatial types) and Snowflake. 


\hi{Datasets.}
First, we use the database generation method described in Section \ref{sec:framework}, and \oursys includes 18 databases, each with versions for all dialects, containing 154 tables and 3003 columns across diverse data types (e.g., UUID, XML).  Second, we have also collected \pnum  translation points  for query translation pair generation (details see Section \ref{subsec:pointcollect}),  which span the six tested dialects and cover diverse categories (see \autoref{tab:point-stat}). Third, 
we get 1114 real-world queries as reference query for generation (see Section \ref{sec:framework}).

\hi{Evaluated Dialect Translators.} We evaluate three rule-based and eight LLM-based dialect translators. 
$(i)$ Rule-based Translators. We select three representative rule-based translators: \orapg~\cite{ora2pg}, \sqlglot~\cite{sqlglot}, \sqlines~\cite{sqlines}.
\orapg translates queries from Oracle, MySQL and SQLite into PostgreSQL, while other two translators support multiple dialects.  $(ii)$ LLM-based Translators. First, we evaluate four advanced LLMs, \gpt~\cite{gpt4o}, \claude~\cite{sonnet}, \deepseekv~\cite{liu2024deepseek} and \vanilladeepseek~\cite{guo2025deepseek}, and two smaller but competitive LLMs \qwencoder~\cite{qwencoder} and \qwen~\cite{qwen}. Second, we  evaluate \cracksql~\cite{zhou2025cracksql} powered by \vanilladeepseek, which detects syntactically incompatible SQL fragments using failure feedback from the target-dialect database, and augments LLM with retrieved syntax documentation to translate the query into the target dialect. Third, we evaluate \mallet~\cite{DBLP:conf/aidm/NgomK24} powered by \vanilladeepseek, which adopts LLMs to generate dialect translation rules using retrieved knowledge, verifies these rules with database execution feedback, and reuses them during test-time translation. Our experiments demonstrate that prompt design impacts accuracy. Our manually crafted prompt serves as a strong baseline, outperforming DsPy~\cite{khattab2024dspy} by 6\% (see Appendix \ref{app:sensitivity-prompt}).

\hi{Workflow and Performance Metrics.}
We evaluate translators by their accuracy over generated query pairs, i.e., the proportion of translated queries equivalent to the ground-truth target-dialect queries, using the equivalence verification method in Section~\ref{sec:validation}. 

\begin{table}[!t]
\caption{Statistics of SQL Query Pairs in Overall Comparison.}\vspace{-1em}
\label{tab:stat-workload}
\resizebox{.93\linewidth}{!}{
\begin{tabular}{ccccc}
\hline

\textbf{\#Translation Point} & \textbf{\#SQL} & \textbf{\#Table} & \textbf{\#JOIN} &  \textbf{\#Sub-Query} \\ \hline
Individual (1)     & \pnum &  3.2 &   3.2 &  1.5  \\  \cline{1-5}
Multiple (2--11)  & 900 &  9.5  & 12.1 & 4.7 \\ \hline
\end{tabular}
}
\vspace{-2em}
\end{table}

\subsection{Overall Performance Evaluation}\label{subsec:overall}

To comprehensively evaluate dialect translators, we generate 1820 query pairs concerning both $(i)$ coverage of the translation points and $(ii)$ diverse point combinations. The workload statistics are summarized in \autoref{tab:stat-workload}. 
Specifically, to ensure full coverage of translation points, we generate one pair per point. For point combinations, we form 5 groups of query pairs varying the number of points per pair: 2–3, 4–5, 6–7, 8–9, and 10-11. For each group, we randomly sample 400, 200, 150, 100, 50 point combinations respectively, and generate translation pairs following the algorithm described in Section \ref{sec:sqlgen}. 
To approximate the distribution of translation-point counts in real-world queries, we randomly sample 100 real-world queries requiring translation and use their observed distribution to guide the allocation of generated query pairs across different groups.

\emph{\textbf{(1) Overall Comparison.}} 
Analyzing the dialect translation results on the generated pairs, we have four observations.
$(i)$ LLM-based translators outperform rule-based translators across all dialects, primarily due to incomplete handcrafted rule coverage for corner-case SQL behaviors.
For instance, \sqlglot fails to translate the \texttt{DATE\_ADD} function in MySQL to Oracle, whereas LLMs can generalize from pretrained SQL knowledge and complete such translation without explicit programming.
$(ii)$ \vanilladeepseek with reasoning outperforms \deepseekv by almost 10\% on average across dialects, underscoring the importance of reasoning capability for LLM-based dialect translation~\cite{huang2022towards}. 
For instance, translating \texttt{EXTRACT(YEAR\_MONTH FROM date\_col)} from MySQL to Oracle requires \texttt{TO\_NUMBER(TO\_CHAR(date\_col, `YYYYMM'))}. DeepSeek-V3 omits the numeric cast, while DeepSeek-R1 produces the complete translation.
$(iii)$ \mallet performs worse than \vanilladeepseek, because of accumulating errors in generated translation rules (e.g., rewriting a / b as CAST(a AS double) / b without considering the case where both a and b are integers).
$(iv)$ Among LLM-based translators, \cracksql performs the best for most dialects. The reasons are two-fold. First, using database feedback and LLM-based semantic judges, \cracksql makes LLMs concentrate on identified dialect-specific SQL fragment (e.g., the \texttt{FROM\_DAYS} function). Second, \cracksql further mitigates hallucinations by retrieving relevant translation knowledge to guide the LLM~\cite{gao2023retrieval,zhang2025sage}. The exceptions are MySQL and Oracle, where \cracksql slightly underperforms \claude and \vanilladeepseek, respectively, due to different LLMs and syntactic hallucinations that cannot be detected by feedback-based validation (see Section \ref{subsec:individual}). 

\begin{table*}[!t]\vspace{-1em}
\caption{Overall Translation Accuracy (\%) over \oursys (MySQL $\rightarrow$ $*$ denotes MySQL as the source dialect for translation).}
\label{tab:acc}
\vspace{-.35cm}
\resizebox{\linewidth}{!}{
\begin{tabular}{lccccccc}
\hline
\textbf{Paradigm} & \textbf{Translator} 
& \textbf{MySQL $\rightarrow$ $*$} 
& \textbf{PostgreSQL $\rightarrow$ $*$} 
& \textbf{Oracle $\rightarrow$ $*$}  
& \textbf{SQLite $\rightarrow$ $*$} 
& \textbf{SQLServer $\rightarrow$ $*$}  
& \textbf{Snowflake $\rightarrow$ $*$}  \\ 
\hline

\multirow{3}{*}{Rule-based} 
& \textbf{SQLGlot~\cite{sqlglot}} 
& 16.2 & 15.5 & 12.7 & 15.5 & 19.9 & 17.2  \\

& \textbf{Ora2Pg~\cite{ora2pg}} 
& 8.0 & -- & 4.3 & -- & 3.1 & -- \\

& \textbf{SQLines~\cite{sqlines}} 
& 17.5 & 11.3 & 11.7 & -- & 18.4 & -- \\ 
\hline

\multirow{8}{*}{LLM-based} 
& \textbf{DeepSeek-V3~\cite{deepseekv3}} 
& 53.0 & 38.2 & 42.6 & 44.2 & 59.0 & 56.0 \\

& \textbf{DeepSeek-R1~\cite{deepseekr1}} 
& 62.5 & 50.8 & \textbf{55.5} & 43.4 & 76.6 & 65.0 \\

& \textbf{Claude Sonnet 4.6~\cite{sonnet}}
& \textbf{63.8} & 50.1 & 51.2 & 44.6 & 79.3 & 66.7 \\

& \textbf{GPT-4o~\cite{gpt4o}}
& 53.0 & 40.8 & 40.4 & 43.0 & 53.3 & 53.1 \\

& \textbf{Qwen3-30B~\cite{qwen}} 
& 45.7 & 34.6 & 30.9 & 40.7 & 50.6 & 44.0 \\

& \textbf{Qwen3-Coder-30B~\cite{qwencoder}} 
& 42.5 & 28.8 & 30.6 & 31.4 & 47.5 & 38.3 \\

& \textbf{Mallet~\cite{DBLP:conf/aidm/NgomK24}}
& 27.6 & 20.0 & 16.0 & -- & -- & -- \\

& \textbf{\cracksql~\cite{zhou2025cracksql}} 
& 63.5 & \textbf{57.0} & 54.3 & \textbf{49.6} 
& \textbf{86.6} & \textbf{68.7} \\

\hline
\end{tabular}}
\vspace{-1em}
\end{table*}

\emph{\textbf{(2) Different Dialect Comparison.}} From the perspective of distinct dialects, we have two observations. $(i)$ For each translator, translation accuracy highly depends on the specific dialects involved. From the perspective of distinct dialects, we have two observations. For instance, \vanilladeepseek achieves accuracy of 62.5\% on translating MySQL to other dialects, but this drops to 43.4\% when translating SQLite to others. This variation results from uneven dialect coverage in LLM training corpora and rule sets.
$(ii)$ Translating between dialects is asymmetric in accuracy, as translation difficulty is not equivalent in opposite directions.
For instance, \texttt{col ILIKE `P'} in PostgreSQL should be translated to \texttt{LOWER(col) LIKE LOWER(`P')} in MySQL, which is already valid in PostgreSQL.


\vspace{-.25em}
\begin{tcolorbox}[enhanced,sharp corners,
	width={8.5cm},
	colback=white,
	borderline={0.3mm}{0.3mm}{white},
	top=.5mm, bottom=.5mm, left=.5mm, right=.5mm]
Finding 1. {\it {Rule-based translators underperform LLM-based ones due to incomplete rule coverage, while stronger reasoning further improves LLM-based translation. \cracksql outperforms most LLM baselines by identifying problematic fragments through syntactic and semantic validation and reducing hallucinations via retrieved knowledge. Accuracy varies across dialects because of uneven rule and training-corpus coverage, and is asymmetric across translation directions due to differences in dialect expressiveness.
}}
\end{tcolorbox}
\vspace{-.5em}


\vspace{-.4em}
\subsection{Individual Translation Point Evaluation}\label{subsec:individual}
\vspace{-.25em}

 \begin{figure}[!t]
  \centering
  \makebox[\linewidth][l]{ 
    \includegraphics[width=\linewidth]{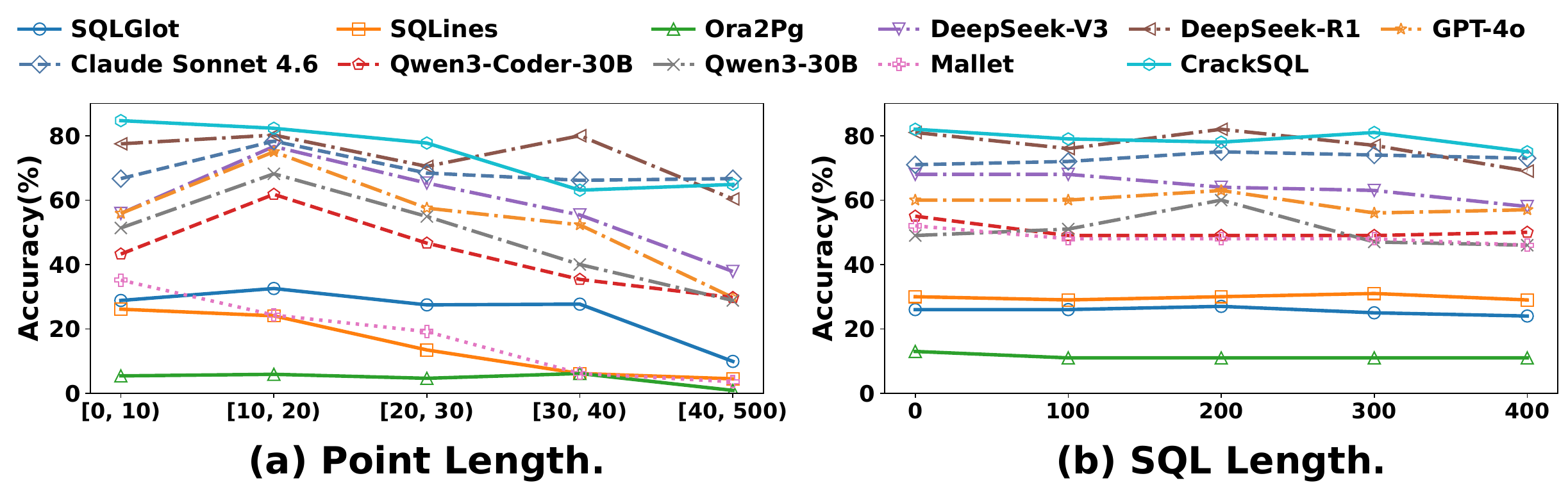}
  }
  \vspace{-2em}\vspace{-.25em}
  \caption{Individual translation point accuracy by varying point length and SQL query length.}
  \label{fig:combined-token-noise}
  \vspace{-1.3em}
\end{figure}

\hi{Translation Point Length.}  An intuitive observation is that longer translation points tend to be more complex, involving more SQL element transformations and resulting in lower translation accuracy. To this end, we define the length of a translation point as the number of tokens. \autoref{fig:combined-token-noise} (a) depicts the translation accuracy on translating points by varying translation point lengths. We have two observations. 
$(i)$ LLM-based translators consistently outperform rule-based translators, similar to overall comparison results in Section \ref{subsec:overall}. $(ii)$ The translation accuracy of all translators declines significantly as the length of the translation point increases. The reasons are two-fold. First, for rule-based translators, longer points involve more syntax elements, reducing rule coverage and increasing the likelihood of rule errors. Second, for LLM-based methods, translating longer points necessitates longer context understanding and reasoning chains, which deteriorates LLM performance~\cite{liu2024lost}.

\hi{SQL Query Length.} We evaluate whether translation-irrelevant SQL fragments affect translation performance. 
We generate four groups with additional lengths of 100, 200, 300, and 400 tokens, respectively.
\autoref{fig:combined-token-noise} (b) shows the accuracy of translating query pairs with different numbers of  length. First, the translation accuracy of rule-based translators is minimally affected by incorporating SQL fragments because they rely on deterministic rules independent of SQL contexts.  However, their accuracy slightly decreases, as the added SQL fragments may trigger incorrect rules. Second, LLM-based translators, except \cracksql and \mallet, severely degrade with increasing additional fragments. That is because translation-irrelevant elements expand the LLM input context, increasing hallucinations and causing omissions of other critical points~\cite{liu2024lost,huang2023survey}. Third, unlike other LLM-based translators, \cracksql performs stable accuracy, because it adopts a feedback-driven mechanism that mitigates the impact of irrelevant fragments.





\begin{tcolorbox}[enhanced,sharp corners,
	width={8.5cm},
	colback=white,
	borderline={0.3mm}{0.3mm}{white},
	top=.5mm, bottom=.5mm, left=.5mm, right=.5mm]
Finding 2. {\it {Dialect translation generally degrades as the length of translation point increases, as longer points introduce greater complexity, hinder rule formalization (for rule-based methods), and necessitate longer contextual reasoning (for LLM-based methods).
Translation-irrelevant parts increase the overall SQL query length, but rule-based translators and \cracksql filter them out through rule matching and feedback-driven mechanisms, respectively, rendering these methods robust to the length inflation. However, other LLM-based translators may involve hallucinations for these translation-irrelevant parts. 
}}
\end{tcolorbox}

 \begin{figure}[!t]
  \centering
  \makebox[\textwidth][l]{ 
    \includegraphics[width=\linewidth]{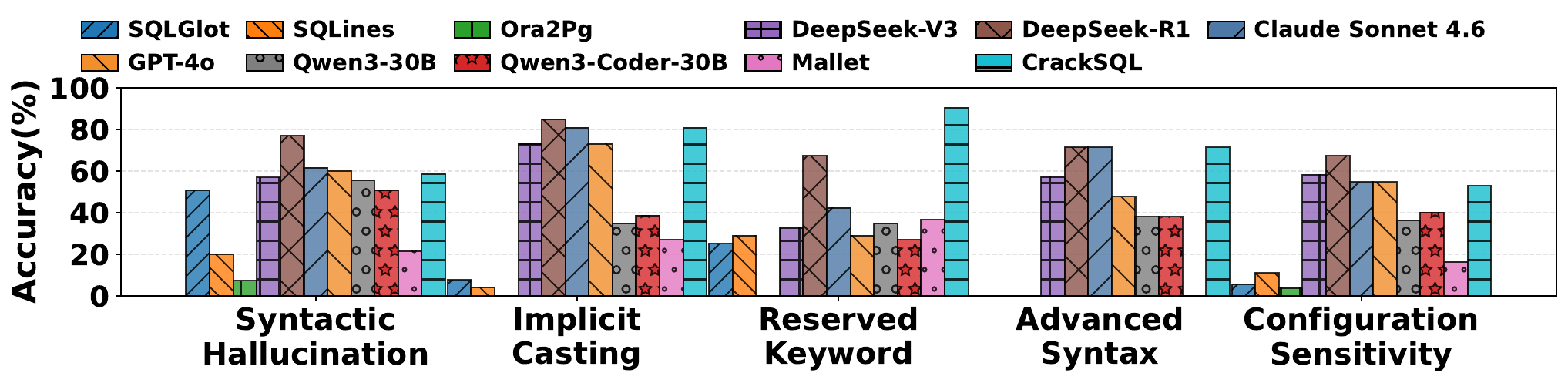}
  }
  \vspace{-2.4em}
  \caption{Translation accuracy of translation points with different characteristics.}
  \label{fig:character}
   \vspace{-2em}
\end{figure}


\hi{Translation Point Characteristics.}
We further evaluate five representative characteristics that cannot be handled by syntactic rewriting alone, including syntactic hallucination, implicit casting, reserved keywords, advanced syntax and configuration sensitivity. 


\emph{\textbf{(1) Syntactic Hallucination.}} Dialect translation may involve syntactic hallucination, where the source query is directly syntactically correct in the target dialect but semantically non-equivalent. 
We evaluate 65 query pairs with syntactic hallucination. The result is shown in \autoref{fig:character}. We have two observations. $(i)$ LLM-based translators consistently outperform rule-based translators in translating syntactic hallucination points, as LLMs already gain relevant insights through extensive pretraining. $(ii)$ \cracksql performs worse than other LLM-based translators, different from overall comparison results in Section \ref{subsec:overall}. This is because syntactic hallucination points conform to the target dialect syntax and are overlooked during validation (e.g., no  syntax errors), thereby triggering no translation. 

\emph{\textbf{(2) Implicit Casting.}} 
Some translation points involve implicit type conversion, such as translating \texttt{date\_col + 1} in MySQL to \texttt{date\_col + INTERVAL 1 DAY} in PostgreSQL. Some translation methods may overlook this type conversion, resulting in translation errors. 
We identify 26 query pairs with implicit casting. We evaluate different translators on these 26 query pairs and the result is summarized in \autoref{fig:character}. We have two observations. First, rule-based translators perform extremely poorly because they have limited support for either data type specification (e.g., DDLs) or operand type resolution, thus failing to detect syntax pieces with implicit casting.  Second, LLM-based translators achieve higher translation accuracy because they determine the type of certain operands by incorporating schema in their contexts, or detecting incompatibilities with database feedback.

\emph{\textbf{(3) Reserved Keywords.}}
Some query pairs contain identifiers that are reserved keywords in other dialects (e.g., \texttt{Date} is a reserved keyword in Oracle but not in MySQL). 
We find 52 such pairs and use them to evaluate translators. The result is summarized in \autoref{fig:character}. We observe inconsistent accuracy across both rule-based and LLM-based translators. This is because rule-based translators vary in their rule support for reserved keywords, and LLMs have inconsistent behavior due to disparities in the coverage of their training data. And \cracksql performs the best by employing database feedback to locate invalid reserved keywords.






\emph{\textbf{(4) Advanced Syntax.}} 
We evaluate four representative categories, including procedural SQL, UDFs, recursive queries, and optimizer hints. We identify 21 such queries and the result is in \autoref{fig:character}. Rule-based translators achieve almost no effective support for these advanced features, whereas LLM-based translators perform substantially better, because advanced syntax translation requires dialect-specific structural rewriting and deeper semantic understanding beyond simple pattern matching. This is especially true for recursive queries, whose translation depends on non-trivial execution logic and equivalent reformulation across dialects.

\emph{\textbf{(5) Configuration Sensitivity.}} Some translation points involve specific parameters or cross-dialect data type mapping policies. We evaluate how these configurations affect different translators. By enumerating all query pairs, we identify 55 sensitivity points using configuration conditions (see Section \ref{subsec:pointdefine}). The results are shown in \autoref{fig:character}. We make two observations. $(i)$ Existing rule-based translators have limited support for configuration-sensitive translations due to a rigid coding framework. $(ii)$ LLM-based translators demonstrate superior accuracy in handling such cases, leveraging their contextual and semantic understanding. For instance, when translating \texttt{CAST(`Oct 10, 2024' AS DATE)} from Oracle to MySQL, LLMs can infer its correct semantics with both the literal format and \texttt{NLS\_DATE\_FORMAT} parameter in the input context.

\vspace{-.75em}

\begin{tcolorbox}[enhanced,sharp corners,
	width={8.5cm},
	colback=white,
	borderline={0.3mm}{0.3mm}{white},
	top=.5mm, bottom=.5mm, left=.5mm, right=.5mm]
Finding 3. {\it {
$(i)$ \cracksql underperforms other LLM-based translators on syntactic hallucination because its validation may overlook semantic errors, highlighting the need for fine-grained semantic reasoning with database feedback. $(ii)$ Reserved-keyword translation remains inconsistent for both LLM- and rule-based methods due to unseen cases and insufficient rule coverage, respectively. $(iii)$ Rule-based translators struggle with implicit casting, advanced syntax, and configuration-sensitive cases because they lack type resolution and semantic reasoning.}}
\end{tcolorbox}



\subsection{Multiple Translation Points Evaluation}

\begin{figure}[!t]
   \vspace{-.5em}
  \centering
  \makebox[\textwidth][l]{ 
    \includegraphics[width=\linewidth]{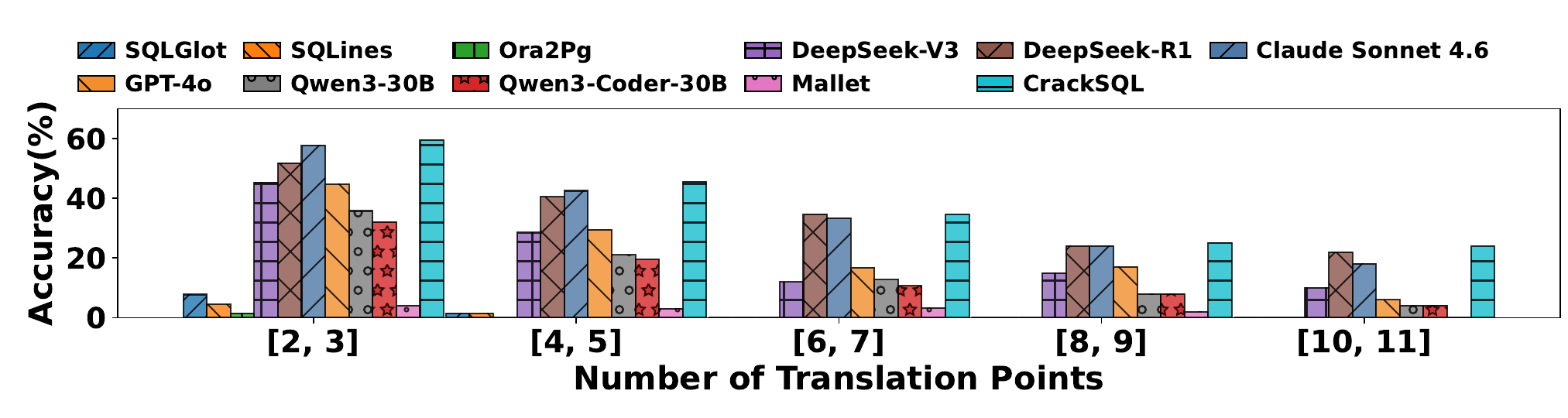}
  }
  \vspace{-3em}
  \caption{Translation accuracy by varying the number of translation points per SQL pair.}
  \label{fig:multipoint}
   \vspace{-1em}
\end{figure}

\hi{Number of Translation Points.} \autoref{fig:multipoint} depicts the accuracy varying the number of translation points per query pair. We have three observations.  $(i)$ The accuracy of all translators degrades severely as the number of translation points increases. This is because a query pair fails if any of its translation points fail, leading to more failures as the number of points per pair increases.  Besides, for LLM-based translators, a higher number of translation points can expand the input context, raising the risk of errors and omissions.
$(ii)$ LLM-based translators outperform rule-based translators in all cases, because the former can do reasoning across different translation points.  $(ii)$ \cracksql is more robust than other LLM-based translators in handling cases with multiple translation points. The reasons are two-fold. First, \cracksql iteratively identifies individual points using database error feedback and LLM-based validation, thereby decomposing the task into simpler point-by-point translations.  Second, by isolating the SQL fragment around each point, \cracksql retrieves more relevant  knowledge for translation.

\begin{tcolorbox}[enhanced,sharp corners,
	width={8.5cm},
	colback=white,
	borderline={0.3mm}{0.3mm}{white},
	top=.5mm, bottom=.5mm, left=.5mm, right=.5mm]
Finding 4. {\it {A higher number of translation points per query pair consistently reduces the accuracy of all translators due to the increased likelihood of failures. \cracksql addresses this issue by localizing each point using database and LLM feedback, and iteratively translating individual points with relevant knowledge.}} 
\end{tcolorbox}


\hi{Interference among Translation Points.} 
We assess whether different translation points affect each other, thereby increasing the complexity.  First, the LLM-based translator \deepseekv degrades due to interference among translation points, because longer context and simultaneous single-step processing of all points increase complexity, leading to errors like point omissions and inequivalent translations. Second, translators except \deepseekv perform robustly to point interference. The reasons are threefold. $(i)$ The translation accuracy of rule-based translators only decreases slightly. That is because they implement the rules programmatically, each independent of the other points. The accuracy degradation arises from rule-implementation errors caused by translation-irrelevant elements introduced during SQL query generation (e.g., literal \texttt{DATE `2025-05-30'}). $(ii)$ Reasoning LLMs like \vanilladeepseek suffer less accuracy loss from point interference. That is because their reasoning capability allows step-by-step decomposition, effectively isolating individual points~\cite{wei2022chain}. $(iii)$ \cracksql maintains more robust accuracy by leveraging LLM and database feedback to identify and translate individual fragments.

\vspace{-.5em}
\begin{tcolorbox}[
	enhanced,
	sharp corners,
	width={8.5cm},
	colback=white,
	borderline={0.3mm}{0.3mm}{white},
	top=1mm,
	bottom=1mm,
	left=1mm,
	right=1mm,
	before skip=12pt,
	after skip=8pt
]
Finding 5. {\it Rules-based translators and \cracksql are robust to translation point interference by identifying and handling each point individually.
Reasoning LLMs facilitate point isolation through stepwise reasoning, whereas vanilla LLMs struggle with long contexts and single-step reasoning.} 
\end{tcolorbox}

\subsection{Verification Runtime}
\label{app:verify}

\begin{table}[!t]
\vspace{-.5em}
\caption{Efficiency on SQL Query Equivalence Verification.}
\label{tab:verify-ratio}
\vspace{-.4cm}
\resizebox{.95\linewidth}{!}{
\begin{tabular}{ccc}
\hline
 \textbf{Method} & \textbf{Verified Query Ratio} & \textbf{Runtime}   \\ \hline
 Execution-based Validation & 72\% & 26.5s  \\  \hline
 Verifier-based Equivalence Verification & 12\% & 64.3s  \\  \hline
 Manual Examination & 16\% & $\sim$5--7min \\  \hline
\end{tabular}
}
\vspace{-1.75em}
\end{table}

We evaluate the runtime of our verification framework in \autoref{tab:verify-ratio}. 
\emph{\textit{(1) Execution-based Validation}} efficiently pre-filters 72\% of inequivalent queries with an average latency of 26.5s, reducing more computationally expensive formal and manual verification. \emph{\textit{(2) Verifier-based Verification}} adapts formal verifiers with dialect-specific query rewrite rules, 
resolving 12\% of the remaining queries. \emph{\textit{(3) Manual Examination.}} supports 16\% of queries with SQL features unsupported by existing formal verifiers. These are resolved through manual examination (taking $\sim$15 person-hours) to ensure final correctness.

 \vspace{-.25em}
\section{Conclusion}
\label{sec:conclusion}
 \vspace{-.25em}

We propose a comprehensive benchmark for evaluating dialect translation methods, named \oursys. First, we generate a comprehensive database covering diverse dialects, schemas, and data values. Next, we introduce \ddl to quantify SQL query complexity and diversity.  Building on \ddl, we generate query translation pairs containing specified translation points. Then, we propose a progressive translation equivalence verification pipeline. Experimental results verify the effectiveness of \oursys.

 \vspace{-.55em}
\section*{Acknowledgment}
Guoliang Li is the corresponding author. This research was funded by NSF of China (62525202, 62232009), National Key R\&D Program of China (2023YFB4503600), Fundamental and Interdisciplinary Disciplines Breakthrough Plan of the Ministry of Education of China (JYB2025XDXM509), Science and Technology Project of the East China Branch of State Grid Corporation of China (52992425001D), and Zhongguancun Lab. 

\clearpage
\newpage

\bibliographystyle{ACM-Reference-Format}
\bibliography{sample-clean}

\clearpage
\newpage
\appendix
\section*{Appendix}

\section{Translation Point Collection} \label{subsec:pointcollect}

We collect translation points using two methods: $(i)$ automatic discovery with LLMs, and $(ii)$ manual aggregation from diverse sources, including documentation, rule-based dialect translation systems, and query logs.

\emph{\textbf{(1) LLM-based Generation.}}
Given database dialect documentation, we use LLMs to automatically extract translation points that map semantically equivalent but syntactically divergent elements across dialects. Specifically, we normalize built-in functions by their names and argument types, and retain source-dialect functions without compatible target-dialect counterparts as candidates. For each candidate, we retrieve the most semantically similar target-dialect element using documentation embeddings, and prompt an LLM to synthesize the corresponding TPDL fields. Any embedding model can be used in this context, and we also evaluate several different embedding models. They have only a slight impact on translation accuracy (see Appendix~\ref{app:embedding-bias}). We retain only translation points whose generated query pairs pass equivalence verification described in Section \ref{sec:validation}.

\emph{\textbf{(2) Manual Generation.}}
We manually augment our collection from hybrid sources. $(i)$ Corrected Inequivalent Queries. We collect inequivalent query pairs from cases with failed verification during LLM-based translation point generation, and real-world queries exhibiting divergent cross-dialect execution, and manually curate the corresponding translation points. $(ii)$ Rule-based Dialect Translator. For each query translation rule established in the system (e.g., SQLines at https://www.sqlines.com/mysql-to-oracle), we formulate corresponding dialect translation points by analyzing the codes, test cases, and documents.

\section{Sensitivity Analysis}
\label{app:sensitivity}

We further analyze the sensitivity of benchmark evaluation results considering three factors, including database schema variations, translation point selection, LLM prompt design and embedding model choice.

\subsection{Sensitivity to Database Schema Variations}
\label{app:sensitivity-schema}

To study the effect of variations in database schemas on translation accuracy, we randomly select 5 tables and 100 corresponding queries from the overall experiment set. For each selected schema, we introduce 10\% additional columns and rename 5\% columns to compare translation accuracies under the original and varied schemas.

The results are shown in \autoref{tab:sensi_eval1}. We observe that database schema variations have no impact on rule-based translators, including SQLGlot, Ora2Pg, and SQLines. This is because these methods rely on schema-agnostic programmatic rule matching rather than schema-dependent reasoning. For LLM-based translators, most methods exhibit a slight performance decline after additional columns are introduced, with an average drop of around 1.2\%. This suggests that increased schema complexity makes it more difficult for these methods to identify relevant columns during dialect translation. In contrast, \cracksql remains unaffected because it does not directly include database schemas in its prompts; instead, it leverages database execution feedback to identify dialect-specific SQL fragments and guide translation. Similarly, \mallet is robust to schema variations because it uses schema-agnostic translation rules generated offline by LLMs.

\subsection{Sensitivity to Translation Point Selection}
\label{app:sensitivity-points}

In this section, we evaluate the effect of translation point selection on the evaluation results. As discussed in Section~\ref{subsec:individual}, dialect translators may exhibit different performance on queries involving different translation points, since these points correspond to SQL fragments with varying lengths and characteristics. To further control this factor, we preserve the overall distribution of translation point lengths and characteristics, and then evaluate the impact of varying the specific selected points. Concretely, we randomly sample two groups of 50 translation points from the overall point collection. For each group, we generate 100 query pairs following the same distribution as in the overall experimental setting. 

The results are summarized in \autoref{tab:sensi_eval2}. We find that translation accuracies vary only slightly across different translation point selections. This suggests that, when the distribution of translation point characteristics is controlled, the overall translation accuracy in the benchmark remains comparable across different sampled point sets. 

\subsection{Sensitivity to LLM Prompt Design}
\label{app:sensitivity-prompt}

We further analyze the sensitivity of LLM-based translators to prompt design. To study the influence of prompt design on the translation accuracy of LLMs, we compare our manually crafted prompt with a prompt optimization baseline based on DsPy~\cite{khattab2024dspy} on 100 sampled queries from our overall dataset. This programmatic framework treats prompting as an optimizable component. Specifically, we randomly generate 150 query pairs following the same distribution as the overall experiment setting. Given training query pairs, DsPy automatically optimizes the prompt by iteratively refining instructions and demonstrations to maximize task-specific performance. For a fair comparison, both methods use \vanilladeepseek as the same foundation model.

The results are shown in \autoref{tab:prompt}.
We find that LLM-based translators are sensitive to prompt design. DsPy achieves an accuracy of 34.6\%, while our manually crafted prompt achieves 41.5\%. This result indicates that prompt design substantially affects translation performance and demonstrates that our manually designed prompt serves as a strong baseline for dialect translation.

\begin{table}[!t]
    \centering
    \caption{Translation Accuracy (\%) Sensitivity to Schema Variation.}\vspace{-1em}
    \label{tab:sensi_eval1}
    \resizebox{\linewidth}{!}{%
    \begin{tabular}{lcc}
        \toprule
        \textbf{Translator}
        & \textbf{Original Schema}
        & \textbf{Varied Schema} \\
        \midrule
        SQLGlot~\cite{sqlglot} 
            & 0.0
            & 0.0 (-0.0) \\
        Ora2Pg~\cite{ora2pg} 
            & 0.0 
            & 0.0 (-0.0) \\
        SQLines~\cite{sqlines} 
            & 0.0
            & 0.0 (-0.0) \\
        \midrule
        DeepSeek-V3~\cite{deepseekv3} 
            & 4.0 
            & 3.0 (-1.0) \\
        DeepSeek-R1~\cite{deepseekr1} 
            & 18.0 
            & 17.0 (-1.0) \\
        Qwen3-30B~\cite{qwen} 
            & 1.0  
            & 0.0 (-1.0) \\
        Qwen3-Coder-30B~\cite{qwencoder} 
            & 2.0 
            & 1.0 (-1.0) \\
        \mallet~\cite{DBLP:conf/aidm/NgomK24} 
            & 0.0 & 0.0 (-0.0) \\
        \cracksql~\cite{zhou2025cracksql} 
            & 18.0 
            & 18.0 (-0.0) \\
        \bottomrule
    \end{tabular}
    }
\end{table} 

\begin{table}[!t]
    \centering
    \caption{Translation Accuracy (\%) Sensitivity to Translation Point Variation.}\vspace{-1em}
    \label{tab:sensi_eval2}
    \resizebox{\linewidth}{!}{%
    \begin{tabular}{lcc}
        \toprule
        \textbf{Translator}
        & \textbf{Original Points}
        & \textbf{Varied Points} \\
        \midrule
        SQLGlot~\cite{sqlglot} 
            & 12.0
            & 11.0 (-1.0) \\
        Ora2Pg~\cite{ora2pg} 
            &  2.0
            & 3.0 (+1.0) \\
        SQLines~\cite{sqlines} 
            & 7.0
            & 8.0 (+1.0) \\
        \midrule
        DeepSeek-V3~\cite{deepseekv3} 
            & 22.0 
            & 22.0 (+0.0) \\
        DeepSeek-R1~\cite{deepseekr1} 
            & 45.0
            & 46.0 (+1.0) \\
        Qwen3-30B~\cite{qwen} 
            & 27.0  
            & 28.0 (+1.0) \\
        Qwen3-Coder-30B~\cite{qwencoder} 
            & 25.0 
            & 27.0 (+2.0) \\
        \mallet~\cite{DBLP:conf/aidm/NgomK24} 
            & 20.0 & 21.0 (+1.0) \\
        \cracksql~\cite{zhou2025cracksql} 
            & 50.0 
            & 52.0 (+2.0) \\
        \bottomrule
    \end{tabular}
    }
\end{table} 

\begin{table}[!t]
\caption{Overall translation accuracy (\%) of \vanilladeepseek with the original prompt and DsPy.}
\label{tab:prompt}
\vspace{-.35cm}
\resizebox{.9\linewidth}{!}{
\begin{tabular}{ccc}
\hline
 Translator & \vanilladeepseek(Manual) & \vanilladeepseek(DsPy) \\ \hline
Accuracy(\%)    & 55.0 & 49.0  \\  \hline
\end{tabular}
}
\vspace{-1em}
\end{table}

\subsection{Bias Analysis of Embedding Model Choice}
\label{app:embedding-bias}

\begin{table}[!t]
\caption{Translation accuracy (\%) of \cracksql using points generated by different embedding models.}
\label{tab:bias}
\vspace{-.35cm}
\resizebox{.9\linewidth}{!}{
\begin{tabular}{ccc}
\hline
 Translator & CrackSQL Embedding & \texttt{Qwen3-Embedding-0.6B}   \\ \hline
\cracksql     & 82.0 & 81.0  \\  \hline
Qwen3-Coder-30B     & 39.0 & 37.0  \\  \hline
\end{tabular}
}
\vspace{-1em}
\end{table}

We further analyze whether using the CrackSQL embedding model during benchmark creation could bias the evaluation results in favor of \cracksql. As described in Section~\ref{subsec:pointcollect}, our benchmark construction pipeline extracts translation points from documentation by identifying syntactically divergent yet semantically equivalent elements. This process is implemented by retrieving functionally similar syntactic elements based on the cosine similarity of their text embeddings. Importantly, this retrieval step is not tied to a specific embedding model and can be instantiated with different text embedding backbones. To evaluate the potential impact of embedding model choice, we conduct an ablation study using two embedding models to generate translation points independently: (1) the CrackSQL embedding model and (2) \texttt{Qwen3-Embedding-0.6B}~\cite{qwen3embedding}, a strong open embedding model reported on the MTEB leaderboard~\cite{muennighoff2023mteb}. Since CrackSQL uses an embedding model with fewer than 1 billion parameters, we select \texttt{Qwen3-Embedding-0.6B} as a comparable alternative of similar scale. For each embedding model, we generate 100 queries based on the resulting translation points, following the same overall benchmark setup.

The results are shown in \autoref{tab:bias}. We observe that the choice of embedding model introduces only a small performance difference. In particular, the accuracy of \cracksql changes from 82.0\% to 81.0\%, while the accuracy of \qwencoder changes from 39.0\% to 37.0\%. Overall, the performance variation remains below 2\%. A possible reason is that the translation points extracted by the two embedding models exhibit similar characteristics and comparable lengths. For example, both sets are dominated by similar function categories such as DATE-related functions, and their average lengths are also close (6.5 tokens for the CrackSQL embedding model versus 5.8 tokens for \texttt{Qwen3-Embedding-0.6B}).

\balance
\end{document}